\newif\ifshowreview
\showreviewfalse 
\newif\ifshowchanges

\showchangesfalse

\documentclass[aps,prd,preprintnumbers,nofootinbib,twocolumn,superscriptaddress,altaffilletter]{revtex4-2}

\usepackage{amsmath,amssymb,amsfonts,mathtools}
\usepackage{graphicx}
\usepackage{pgfplots}
\pgfplotsset{compat=1.16}
\usepackage{bm}
\usepackage{hyperref}
\usepackage{xcolor}
\newcommand{\RevisionFive}[1]{#1}
\colorlet{BLUE}{blue}
\usepackage[normalem]{ulem}

\DeclareRobustCommand{\ReviewAdd}[1]{\ifshowreview{\color{blue}#1}\else#1\fi}
\DeclareRobustCommand{\ReviewDel}[1]{\ifshowreview{\color{black}\sout{#1}}\fi}
\DeclareRobustCommand{\ReviewReplace}[2]{\ReviewDel{#1}\ifshowreview\space\fi\ReviewAdd{#2}}

\definecolor{SuggestionGreen}{RGB}{0,125,45}

\newcommand{\added}[1]{\ifshowchanges{\color{blue}#1}\else#1\fi}
\newcommand{\deleted}[1]{\ifshowchanges{\color{black}\sout{#1}}\fi}

\newcommand{\mathdeleted}[1]{\ifshowchanges\text{\color{black}\sout{\ensuremath{#1}}}\fi}
\newcommand{\mathreplace}[2]{\mathdeleted{#1}\mathadded{#2}}
\definecolor{RevisionPurple}{RGB}{112,48,160}
\colorlet{REVISIONPURPLE}{RevisionPurple}

\newcommand{\purpledeleted}[1]{\deleted{#1}}

\newcommand{\purplemathdeleted}[1]{\mathdeleted{#1}}

\hypersetup{colorlinks=true,linkcolor=.,citecolor=.}
\ifshowchanges
  \hypersetup{urlcolor=blue}
\else
  \hypersetup{urlcolor=black}
\fi
\usepackage{orcidlink,etoolbox}
\makeatletter
\patchcmd{\@affil@script}
  {\def\@thefnmark{#1}}
  {\def\@thefnmark{\added{\@fnsymbol{#1}}}}
  {}{\PackageError{author-format}{REVTeX affiliation marker patch failed}{}}
\def\@affilcomma#1#2{%
 \@ifx{\z@#1}{%
  \@ifx{\relax#2}{}{\@affilcomma{#2}}%
 }{%
  \added{\@fnsymbol{#1}}%
  \@ifx{\relax#2}{}{%
   \@ifx{\z@#2}{\@affilcomma}{,\,\@affilcomma{#2}}%
  }%
 }%
}
\makeatother
\usepackage{enumitem}
\usepackage{microtype}

\newcommand{\Schw}[2]{\left\{#1,#2\right\}}
\newcommand{\dd}{\mathrm{d}}

\begin{document}

\title{Shaping Cosmic Expansion with a Time-Asymmetric Vacuum}

\author{Soumya Chakrabarti\,\orcidlink{0000-0001-7255-9303}}
\email{soumya.chakrabarti@vit.ac.in}
\affiliation{School of Advanced Sciences, Vellore Institute of Technology,
Tiruvalam Rd, Katpadi, Vellore, Tamil Nadu 632014, India}

\author{Michael R. R. Good\,\orcidlink{0000-0002-0460-1941}}
\email{muon@asu.edu}
\affiliation{Physics Department \& Energetic Cosmos Laboratory,
Nazarbayev University, Astana 010000, Qazaqstan}
\affiliation{Leung Center for Cosmology \& Particle Astrophysics,
National Taiwan University, Taipei 10617, Taiwan}
\affiliation{Beyond Center for Fundamental Concepts in Science,
Arizona State University, Tempe, AZ 85287, USA}

\date{\today}

\begin{abstract}
\ReviewReplace{We propose a unified cosmic expansion driven solely by a time-asymmetric gravitational vacuum using the \textit{cosmological sum rule}, defined using a Schwarzian derivative of the scale factor.}{We reconstruct a spatially flat vacuum solution of time-asymmetric gravity that satisfies the Schwarzian cosmological sum rule.} \ReviewReplace{As a framework, we use a time-asymmetric extension of GR, in which the}{In this theory the} Hamiltonian constraint is modified by the global spatial volume and the trace of the gravitational momentum. \ReviewReplace{We consider cosmological solutions in this theory in the absence of matter. Using the Schwarzian derivative associated with the scale factor, we preserve a global cosmological sum rule through appropriate asymptotic boundary conditions. Using this as a kinematic constraint, we describe a behavior of the universe that admits}{The solution admits} \ReviewReplace{an early coasting phase, immediately followed by}{an initial coasting limit followed by} early accelerated expansion and a smooth transition through intermediate deceleration to a late-time de Sitter expansion. \ReviewAdd{The Schwarzian of the scale factor must change sign at least once in each of the three phases.} We further discuss the effective equation of state of the modified vacuum and derive the condition for crossing the phantom divide. 
\end{abstract}

\maketitle

\section{Introduction}

The subject of modern cosmology is built around a few counterintuitive notions. One of them is the accelerated expansion of the Universe \cite{accel0, accel1, accel2, accel3, accel4}. Theoretically, this expansion is described in General Relativity (GR), through mathematical models built from the solutions of the Einstein field equations. Among these models, $\Lambda$CDM remains the one most referred to. The physical significance of this model rests upon the celebrated cosmological constant $\Lambda$, which is associated with a constant vacuum-energy density and a negative effective equation of state, $\omega = -1$. The model has been through a lot of scrutiny over the years \cite{cc1, cc2} but continues to provide motivation for alternative theories in which the effective energy density and pressure evolve dynamically with cosmic time. These are popularly classified as \textit{dynamical dark energy} \cite{de1, de11} and include either a modified matter sector (such as quintessence, k-essence) \RevisionFive{\cite{de2, de3, kessence, de5}} or a modified geometry \cite{mod1, mod2, mod3, mod4, mod5, mod6, mod7, mod8, mod9, mod10, mod11, mod12, mod13, mod14}. Some of these models even propose that the effective equation of state not only evolves but also may evolve across the so-called phantom divide $\omega = -1$ \cite{pd1, pd2, pd3}. Phenomenologically\ReviewAdd{,} \ReviewReplace{these modifications are}{a modification of the pressureless $\Lambda=0$ model in GR is} indeed required\ReviewAdd{ to account for the observed late-time acceleration}. However, there is a lack of physical motivation behind these modifications from a fundamental physics point of view. We try to look beyond the conventional models and discuss if the gravitational vacuum itself can drive the expansion of the Universe due to its structure. We explore this question in a theory of gravity that allows a departure from time-reversal symmetry \cite{Cortes, leon, Cortes1}. Our interest is to see if this asymmetry can allow an accelerating solution in vacuum and describe a \textit{cosmic acceleration from nothing}. In such a case, an independent prescription of dark energy at the outset can be deemed redundant.   \\

We motivate this idea of an acceleration of an empty universe using a kinematic construction built using the Schwarzian derivative. It has been proposed quite recently that in GR, an expanding Universe need not originate from a hot, dense state (singularity), but can emerge from vacuum plus quantum fluctuations as a Milne-like geometry \cite{linder}. It has also been discussed that the vacuum structure in this case can be modeled as an entropy correction \cite{sc}. In these approaches, the Schwarzian derivative has been used to provide a kinematic description of the expansion through an integral constraint, commonly referred to as the global \textit{cosmological sum rule}. The underlying mathematical structure is closely related to the projective symmetry group \ReviewReplace{$SL(2,\mathbb{R})$}{$\mathrm{PGL}(2,\mathbb{R})$}. This structure finds applications in M\"obius transformations, conformal field theory and Lorentzian symmetry \cite{schwarzian}. Schwarzian kinematics also appears in the low-energy description of the Sachdev-Ye-Kitaev model \cite{schwarzapp1}, the boundary dynamics of Jackiw-Teitelboim gravity \cite{schwarzapp2, schwarzapp3}, \RevisionFive{quantum field theory in curved spacetime \cite{schwarzapp4}, and radiation from moving mirrors \cite{schwarzapp5, schwarzapp6, Zhakenuly2021Power, Good2019NullShell}}. For a homogeneous and isotropic Friedmann-Robertson-Walker (FRW) universe, the Schwarzian derivative of the scale factor is defined as
\begin{equation}
\{a,t\} = \frac{\dddot a}{\dot a} - \frac{3}{2}\left(\frac{\ddot a}{\dot a}\right)^2 = H^2\left(j-\frac{3}{2}q^2\right),
\end{equation}
where $H=\dot a/a$, $q=-a\ddot a/\dot a^2$ and $j=a^2\dddot a/\dot a^3$ denote the Hubble, deceleration and jerk parameters, respectively. An important property is that the Schwarzian is independent of the spatial curvature $k$. Using the Schwarzian one can define the integral identity
\begin{equation}
\int_{0}^{\infty} \frac{\{a,t\}}{\sqrt{\dot a}}\,dt = \left[\frac{\ddot a}{(\dot a)^{3/2}}\right]_{0}^{\infty}.
\end{equation}
Under suitable asymptotic conditions, the boundary contributions vanish and one obtains the cosmological sum rule \cite{linder, linderprime, sc}. In GR, a Milne metric ($a(t)\propto t$) can force the initial boundary term to vanish, while a broad class of power-law/asymptotically de Sitter solutions can provide a vanishing late-time boundary term at $t \to \infty$. Therefore, in GR, using the sum rule one can describe the two extreme limits of the global expansion history.  \\

Our interest is in a modified structure of the vacuum. We find the framework in a time-asymmetric extension of GR, in which the Hamiltonian constraint is modified by a term depending on the global spatial volume and the trace of the gravitational momentum \cite{Cortes, leon}. This construction breaks time-reversal symmetry but preserves the relevant constraint structures and local gravitational degrees of freedom under suitable conditions. The resulting cosmological field equations carry a volume-dependent modification. We explore if these modified vacuum field equations can generate expansion histories compatible with the early and late-time acceleration of the universe while retaining an appropriate integral constraint through the Schwarzian-driven sum rule. We further explore and propose a geometry suitable for a unified expansion history as well.   \\

The significance of this approach lies in shifting the origin of cosmic acceleration from an additional energy component to the structure of the gravitational vacuum itself. \ReviewReplace{Unlike conventional dark-energy descriptions, in which acceleration is attributed to a cosmological constant or a separately prescribed dynamical field, our framework explores whether time-reversal asymmetry in the Hamiltonian can generate the required expansion.}{The homogeneous vacuum equations depend on $f^2$ and admit the time reverse of each expansion history \cite{Cortes}.} We reconstruct the vacuum deformation from a prescribed expansion history. We use the cosmological sum rule and the Raychaudhuri equation to provide a kinematic constraint on the evolution. 

\section{Schwarzian derivative and an Integral Sum Rule: A Review}
For a sufficiently differentiable function $y(x)$, with $y'\ne0$ (a prime denotes differentiation with respect to the argument), the Schwarzian derivative is a kinematic quantity defined as
\begin{equation}
\{y,x\}=\frac{y'''}{y'}-\frac{3}{2}\left(\frac{y''}{y'}\right)^2=\left(\frac{y''}{y'}\right)'-\frac12\left(\frac{y''}{y'}\right)^2.
\label{eq:schw}
\end{equation}
It measures the failure of a map to be locally fractional-linear M\"obius. In particular,
\begin{equation}
\left\{\frac{Ay+B}{Cy+D},x\right\}=\{y,x\},\qquad AD-BC\ne0.
\end{equation}
A vanishing Schwarzian characterizes fractional-linear functions on intervals where the derivatives are well-defined,
\begin{equation}
\{y,x\}=0\quad\Longleftrightarrow\quad y(x)=\frac{Ax+B}{Cx+D}.
\end{equation}

The Schwarzian is not a tensor under arbitrary reparameterizations, but its transformation law contains a projective connection. This makes it a useful object in one-dimensional projective geometry and in theories where reparameterization modes are dynamically relevant. For an expanding cosmological background, one can define the Schwarzian derivative of the scale factor as
\begin{equation}
\Schw{a}{t} \equiv \frac{\dddot a}{\dot a} - \frac{3}{2}\left(\frac{\ddot a}{\dot a}\right)^2,
\label{eq:schwarzian_def}
\end{equation}

Introducing $\chi(t)\equiv\frac{1}{2}\ln\dot a$ and $\dot\chi=\ddot a/(2\dot a)$, the Schwarzian can be written \ReviewReplace{as a total derivative}{in the form}
\begin{equation}
\Schw{a}{t} = 2\left(\ddot\chi-\dot\chi^2\right) = 2e^\chi\frac{\dd}{\dd t}\left(e^{-\chi}\dot\chi\right).
\label{eq:schw_chi}
\end{equation}

Integrating over an arbitrary interval $[t_1,t_2]$, one finds
\begin{equation}
\int_{t_1}^{t_2}\frac{\Schw{a}{t}}{\sqrt{\dot a}}\,\dd t = \left[\frac{\ddot a}{(\dot a)^{3/2}}\right]_{t_1}^{t_2}.
\label{eq:sumrule}
\end{equation}

Eq. \eqref{eq:sumrule} is a kinematic identity. If $t_1$ and $t_2$ are two distinct points of zero acceleration, satisfying $\ddot a(t_1)=\ddot a(t_2)=0$, then
\begin{equation}
\int_{t_1}^{t_2} \frac{\Schw{a}{t}}{\sqrt{\dot a}}\,\dd t=0.
\label{eq:finite_sumrule}
\end{equation}

One can integrate Eq. \eqref{eq:sumrule} over the entire cosmological history as
\begin{equation}
\int_{0}^{\infty} \frac{\Schw{a}{t}}{\sqrt{\dot a}}\,\dd t = \left[\frac{\ddot a}{(\dot a)^{3/2}}\right]_{0}^{\infty}.
\label{eq:global_schwarzian_sumrule}
\end{equation}
For an initial Milne-like expansion $a(t)\sim t$ at $t\rightarrow 0^{+}$\ReviewAdd{ with $\dot a\to1$ and $\ddot a\to0$}, the initial boundary contribution vanishes. The late-time contribution also vanishes for a power-law expansion \ReviewReplace{$a(t)\sim t^{n}$}{$a(t)\propto t^{n}$} with $n>0$, or for an asymptotically de Sitter universe\ReviewAdd{ with $H\to H_\infty>0$ and $\dot H\to0$} \cite{linder}. Taking into account these boundary conditions, one writes the global cosmological sum rule as
\begin{equation}
\int_{0}^{\infty} \frac{\Schw{a}{t}}{\sqrt{\dot a}}\,\dd t=0.
\label{eq:global_sumrule}
\end{equation}

We consider the significance of this sum rule beyond GR. We explore whether the vanishing of a weighted Schwarzian integral can be regarded as a global kinematic selection condition on cosmological evolution, even when the underlying gravitational dynamics is time-asymmetric.

\section{Time-asymmetric Extension of General Relativity: A Review}
\label{sec:time_asymmetric_gravity}
In this section, we review the time-asymmetric extension of GR, in brief \cite{Cortes, leon, Cortes1}. We use the conventional ADM normalization, with $G$ denoting Newton's constant, and write the momentum-linear coefficient as $2f(V)$. This defines $f$ so that its Friedmann contribution is $f^2$.  \\

In the canonical formulation of GR, the spacetime geometry is decomposed into spatial hypersurfaces labeled by a time parameter. Let $\Sigma$ denote a spatial slice, with induced metric $g_{ab}$ and conjugate momentum $\pi^{ab}$. The trace of the momentum is $\pi \equiv g_{ab}\pi^{ab}$. The lapse function $N$ and shift vector $N^a$ describe the deformation of the spatial hypersurfaces along the spacetime evolution. The canonical action of GR, including a cosmological constant and matter, takes the form\ReviewAdd{ (with the matter kinetic terms implicit here and below)}
\begin{equation}
S_{\mathrm{GR}} = \int \mathrm{d}t \int_{\Sigma}\mathrm{d}^{3}x \left[\pi^{ab}\dot g_{ab} - N\mathcal{H}_{\mathrm{ADM}} - N^a\mathcal{D}_a \right],
\label{eq:ADM_action}
\end{equation}
where the Hamiltonian constraint is \cite{adm}
\begin{align}
\mathcal{H}_{\mathrm{ADM}}
={}&
-\frac{\sqrt{g}}{{16\pi G}}(R-2\Lambda)
\nonumber\\
&+\frac{{16\pi G}}{\sqrt{g}}
\left(
\pi^{ab}\pi_{ab}-\frac{1}{2}\pi^2
\right)
+\mathcal{H}^{\Psi}.
\label{eq:ADM_constraint}
\end{align}
$\mathcal{D}_a=0$ is the spatial diffeomorphism constraint. Here $R$ is the Ricci scalar of the spatial metric, $g$ denotes the determinant of $g_{ab}$, and $\mathcal{H}^{\Psi}$ represents the matter contribution. The precise form of the matter constraints depends on the matter fields under consideration. In the canonical description, time reversal acts on the configuration and momentum variables as
\begin{equation}
t\longrightarrow -t,~~g_{ab}\longrightarrow g_{ab},~~\pi^{ab}\longrightarrow -\pi^{ab}.
\label{eq:time_reversal}
\end{equation}
Since the gravitational kinetic term in Eq. \eqref{eq:ADM_constraint} is quadratic in the momenta, the standard gravitational Hamiltonian constraint is invariant under this transformation. This is the canonical manifestation of the time-reversal symmetry.  \\

The cosmological evolution, however, is not determined by the Hamiltonian constraint alone. A choice of temporal gauge is needed to specify how the spatial hypersurfaces are arranged through spacetime. A particularly useful choice is the \emph{constant mean curvature} (CMC) gauge. The mean curvature of a spatial hypersurface is the trace of its extrinsic curvature $K \equiv g^{ab}K_{ab}$, which measures the average rate at which the hypersurface is embedded in spacetime. A CMC foliation is one in which this trace is spatially constant on each hypersurface. Its value may vary from one slice to another, so CMC does not imply that the spacetime is static or that the expansion is constant in time. In terms of the canonical momentum, the CMC condition can be expressed as
\begin{equation}
\pi-\sqrt{g}\,\langle\pi\rangle=0,
\label{eq:CMC_condition}
\end{equation}
where the spatial average of the momentum density is defined by
\begin{equation}
\langle\pi\rangle \equiv \frac{\displaystyle\int_{\Sigma}\pi\,\mathrm{d}^{3}x}{\displaystyle\int_{\Sigma}\sqrt{g}\,\mathrm{d}^{3}x}.
\label{eq:spatial_average}
\end{equation}
We take compact spatial slices without boundary; the FRW metric specifies their local geometry \cite{Cortes}. The total spatial volume of the hypersurface is
\begin{equation}
V\equiv\int_{\Sigma}\sqrt{g}\,\mathrm{d}^{3}x.
\label{eq:spatial_volume}
\end{equation}
Thus, Eq. \eqref{eq:CMC_condition} states that the trace of the canonical momentum, divided by the local volume element, is constant across each spatial slice.  \\

The CMC condition serves as a gauge-fixing condition for the Hamiltonian constraint. Together, these conditions determine the temporal slicing of the spacetime \cite{cmc1, cmc2, cmc3}. The CMC choice is particularly useful in the present construction because it provides a natural global spatial quantity, namely $V$, on which a modification of the Hamiltonian constraint can depend.  \\

A key observation in the canonical framework is that one may modify the Hamiltonian constraint by adding a term linear in the trace of the momentum. A constant coefficient multiplying $\pi$ introduces a characteristic scale into the gravitational Hamiltonian. More generally, the coefficient can be promoted to a function of the global spatial volume. This leads to the time-asymmetric extension to be considered here, written as
\begin{align}
\mathcal{H}^{\mathrm{new}}
={}&
-\frac{\sqrt{g}}{{16\pi G}}(R-2\Lambda)
\nonumber\\
&+\frac{{16\pi G}}{\sqrt{g}}
\left(
\pi^{ab}\pi_{ab}-\frac{1}{2}\pi^2
\right)
\nonumber\\
&+{2f(V)}\pi+\mathcal{H}^{\Psi}=0.
\label{eq:ham}
\end{align}
The function $f(V)$ is not fixed a priori and parameterizes the modification. Its dependence on the global volume allows the effective scale associated with the new contribution to evolve with the size of the spatial hypersurface. Under time reversal, the new term transforms as ${2f(V)}\pi\longrightarrow - {2f(V)}\pi$, because the spatial metric and hence $V$ remain unchanged, whereas $\pi$ changes sign. Therefore, for a nonvanishing $f(V)$, the modified constraint is not invariant under the transformation in Eq.~\eqref{eq:time_reversal}. This is the origin of the designation \emph{`time-asymmetric gravity'}. This modification changes the field equations and in turn the cosmological background dynamics through its dependence on the global spatial volume. The associated canonical action is \cite{Cortes, ashtekar}
\begin{equation}
S_{\mathrm{new}} = \int\mathrm{d}t \int_{\Sigma}\mathrm{d}^{3}x \left[\pi^{ab}\dot g_{ab} - N\mathcal{H}^{\mathrm{new}} - N^a\mathcal{D}_a \right].
\label{eq:new_action}
\end{equation}

To derive the cosmological field equations, a homogeneous and isotropic FRW line element can be taken as
\begin{equation}
\mathrm{d}s^2 = -\mathrm{d}t^2 + a^2(t)\left[ \frac{\mathrm{d}r^2}{1-kr^2} + r^2\mathrm{d}\Omega^2 \right],
\label{eq:FRW_metric}
\end{equation}
where $k=0,+1,-1$ corresponds to spatially flat, positively curved, and negatively curved geometries, respectively. For a homogeneous metric, the spatial volume is $V(t)=V_0a^3(t)$, where $V_0$ is the fixed total comoving volume. A three-torus is one choice for the flat case. Therefore, the scale-factor-dependent modification becomes
\begin{equation}
f(a)\equiv f(V_0a^3) \Rightarrow \frac{\mathrm{d}f}{\mathrm{d}a} = \frac{3V}{a}\frac{\mathrm{d}f}{\mathrm{d}V}.
\label{eq:df_da}
\end{equation}

From the modified canonical action, imposing a homogeneous perfect-fluid description for matter one can derive the modified Friedmann equations as \cite{Cortes1}. We retain $g_{tt}=-N(t)^2$ and zero shift during variation. For minimally coupled matter whose Hamiltonian is independent of the gravitational momentum, write $\mathcal H^{\Psi}=\sqrt g\,\rho$, where $\rho$ is the energy density. With an isotropic momentum, Hamilton's equation gives
\begin{equation}
\begin{aligned}
\pi^{ab}&=P(t)\sqrt g\,g^{ab},\qquad H_N=\frac{\dot a}{Na},\\
H_N&=f(a)-8\pi G P.
\end{aligned}
\label{eq:momentum_hubble}
\end{equation}
The Hamiltonian constraint reduces to
\begin{equation}
-\frac{6k/a^2-2\Lambda}{16\pi G}
-24\pi G P^2+6fP+\rho=0.
\label{eq:homogeneous_constraint}
\end{equation}
Substituting $P=(f-H_N)/(8\pi G)$ yields
\begin{equation}
H_N^2+\frac{k}{a^2} = \frac{\Lambda}{3}+\frac{8\pi G}{3}\rho+f(a)^2.
\label{eq:frw_with_lapse}
\end{equation}
Choose cosmic time, $N=1$, after variation. Matter conservation gives $\dot\rho+3H(\rho+p)=0$; differentiating Eq.~\eqref{eq:frw_with_lapse} and dividing by $2H$ on the expanding branch gives the second Friedmann equation below. We henceforth set the bare cosmological constant $\Lambda = 0$.
\begin{eqnarray}\label{eq:frw1}
&& H^2+\frac{k}{a^2} = \frac{8\pi G}{3}\rho+f(a)^2,\\&&\label{eq:frw2}
\dot H-\frac{k}{a^2} = -4\pi G(\rho+p) +a f(a)\frac{\mathrm{d}f}{\mathrm{d}a}.
\end{eqnarray}
$H\equiv\frac{\dot a}{a}$ is the Hubble parameter, and $\rho$ and $p$ are the energy density and pressure of the matter fluid. Combining Eqs. \eqref{eq:frw1} and \eqref{eq:frw2} one can derive the Raychaudhuri (acceleration) equation as
\begin{equation}
\frac{\ddot a}{a} = -\frac{4\pi G}{3}(\rho+3p) + f(a)^2 + a f(a)\frac{\mathrm{d}f}{\mathrm{d}a}.
\label{eq:accel}
\end{equation}
Using Eq. \eqref{eq:df_da}, this can equivalently be written in terms of the global spatial volume as
\begin{equation}
\frac{\ddot a}{a} = -\frac{4\pi G}{3}(\rho+3p) + f(V)^2 + 3Vf(V)\frac{\mathrm{d}f}{\mathrm{d}V}.
\label{eq:accel_volume}
\end{equation}

Our aim is to explore if the time-asymmetry driven gravitational vacuum itself can accommodate a cosmic acceleration without any additional stress-energy component. Therefore we focus on the vacuum equations, setting $\rho = p = 0$. We employ the Schwarzian sum rule as a kinematic selection criterion to examine the admissibility of an expansion history. These phases of expansion can be realized in isolation, i.e., as an initial inflation and a late-time acceleration at two boundaries of the Schwarzian integral; or they can be realized as a unified description of different acceleration phases. With this motivation, we first examine the simplest possibility in the absence of matter: \RevisionFive{an interval of vanishing acceleration} and solve for $f(V)$. Next, we propose a generalization and construct a transient-saturating vacuum deformation that can interpolate between an initially Milne-like expansion and a late-time de Sitter phase, with an intermediate decelerating epoch, and simultaneously, can satisfy the global Schwarzian sum rule.

\section{A Vacuum expansion and the coasting solution}
\label{subsec:vacuum_coasting}
In vacuum, we set $\rho=0$ and $p=0$ and restrict ourselves to spatially flat geometry, i.e., $k=0$. \ReviewAdd{We choose $f(a)>0$ on the expanding branch. }The first modified Friedmann equation becomes
\begin{equation}
H^2=f(a)^2 \Rightarrow H = f(a) > 0 \Rightarrow \dot a=a f(a).
\label{eq:vacuum}
\end{equation}
This first-order equation determines the vacuum expansion once a functional form of $f(a)$ is specified. We recall that the implementation of the integral sum rule requires that $\frac{\ddot a}{(\dot a)^{3/2}}$ \ReviewReplace{must vanish}{have equal endpoint limits}. This can happen at the zeros of acceleration. From Eq. (\ref{eq:global_schwarzian_sumrule}) and Eq. \eqref{eq:accel} we identify the vacuum solution with vanishing acceleration as
\begin{equation}
\frac{\ddot a}{a} = f(a)^2 + a f(a)\frac{\mathrm{d}f}{\mathrm{d}a} = 0.
\label{eq:zero_acceleration}
\end{equation}
For all $f(a)\neq 0$, this can be solved straightaway 
\begin{equation}
f(a)=\frac{F}{a},
\label{eq:coastf}
\end{equation}
where $F$ is a constant. Substituting this result into the vacuum Friedmann equation yields $H=\frac{F}{a}$, solving which we find that
\begin{equation}
a(t)=F(t-t_c),
\label{eq:coasting_solution}
\end{equation}
where $t_c$ is an integration constant. For an expanding solution, $F>0$ and the time interval can be chosen such that $a(t)>0$. Thus, the vacuum modification admits an exact coasting solution. We can also express the result in terms of the global volume, $V=V_0a^3$, as $f(V)=C V^{-1/3}$ where $F=C V_0^{-1/3}$. \\

An important observation is that the zero-acceleration condition derived above is independent of the spatial curvature, since the curvature contributions cancel identically in the modified Raychaudhuri equation. Consequently, the vacuum relation $f(a)=F/a$ holds for spatially flat, open and closed FRW geometries. Substitution into the first Friedmann equation gives
\begin{equation}
H^2=\frac{F^2-k}{a^2} \Rightarrow a(t)=\sqrt{F^2-k}\,(t-t_c),
\end{equation}
provided $F^2>k$. Thus, the character of the vacuum solution is preserved for different spatial curvatures, although the normalization of the expansion rate depends on $k$. The choice $k=-1$ and $F = 0$ (the undeformed limit) recovers the standard Milne metric. Since the scale factor is linear in cosmic time, its Schwarzian derivative vanishes identically, and the corresponding global Schwarzian sum rule is automatically satisfied.  \\

The coasting solution is therefore selected by imposing zero acceleration throughout a vacuum interval. A Milne-like expansion is one sufficient realization of the initial sum-rule boundary condition, but the sum rule does not uniquely select it. Here Milne-like refers only to a linear scale factor: the spatially flat coasting solution is not the Milne spacetime and retains an initial curvature singularity. In the next section, we consider the possibility of departing from a coasting trajectory by constructing a nontrivial deformation of the vacuum.

\section{A Transient-Saturating Vacuum Deformation}
\label{sec:transient_saturating}

The spatially flat time-asymmetric vacuum field equations can be written as
\begin{equation}
H=f(a),~~ u(a)\equiv\dot a=af(a).
\end{equation}
We construct $u(a)$ such that it can describe \ReviewReplace{three distinct asymptotic phases}{three successive phases},
\begin{equation}
u(a) = F + Ca^p e^{-a/a_*} + La\left[1-e^{-(a/a_*)^m}\right],
\label{eq:adot_transient_saturating}
\end{equation}
where $(F, C, L, a_*, m) > 0$ and $p>1$. The first term is inspired by the constant $\dot{a}$ for a pure time-asymmetric vacuum (see Eq. (\ref{eq:vacuum}) and Eq. (\ref{eq:coastf})), which generates a Milne-like coasting regime at early times. The second term is a transient contribution which becomes negligible at large values of scale factor. The last term switches itself on gradually and approaches a term linear in $a$, allowing the expansion to approach a de Sitter phase at late times. The construction is purely motivated by the requirement that the vacuum expansion should possess a nontrivial intermediate evolution while retaining suitable boundary behavior for the global cosmological sum rule. The Hubble parameter corresponding to Eq. (\ref{eq:adot_transient_saturating}) is
\begin{equation}
H(a)=\frac{F}{a} + Ca^{p-1}e^{-a/a_*} + L\left[1-e^{-(a/a_*)^m}\right].
\label{eq:H_transient_saturating}
\end{equation}

For the subsequent analysis, we introduce the dimensionless variables and parameters as
\begin{equation}
x=\frac{a}{a_*},~~\alpha=\frac{Ca_*^p}{F},~~\beta=\frac{La_*}{F}.
\label{eq:dimensionless_parameters_us}
\end{equation}
Eq. (\ref{eq:adot_transient_saturating}) then becomes
\begin{equation}
\dot a=F U(x),~U(x)=1+\alpha x^p e^{-x} + \beta x\left(1-e^{-x^m}\right).
\label{eq:U_dimensionless}
\end{equation}
For positive $\alpha$ and $\beta$, $U(x)>0$ for all $x>0$. Consequently, the model describes a regular expanding branch with $\dot a>0$ throughout its evolution. Since $\dot a=u(a)$, the acceleration can be written as $\ddot a=u\frac{du}{da}$. Using Eq. (\ref{eq:U_dimensionless}) we can also write the acceleration as
\begin{equation}
\frac{\ddot a}{a} = \frac{F^2}{a_*^2}\frac{U U_x}{x}.
\label{eq:acceleration_us}
\end{equation}
Therefore, on the expanding branch, the sign of the acceleration is determined entirely by $U_x$. \\

We first examine the early-time limit $a \to 0$, or equivalently $x \to 0$. Expanding the exponential functions,
\begin{equation}
U(x)=1+\alpha x^p+\beta x^{m+1} + \mathcal O(x^{p+1},x^{2m+1}).
\label{eq:U_early_us}
\end{equation}
Therefore, in the limit $x \to 0$,
\begin{equation}
\dot a \to F,~~ a(t)\sim F(t-t_0),
\label{eq:early_coasting_us}
\end{equation}
where $t_0$ denotes the initial time. The initial expansion remains Milne-like. From Eq. (\ref{eq:acceleration_us}), the leading contributions to the acceleration are
\begin{equation}
\frac{\ddot a}{a} \sim \frac{F^2}{a_*^2} \left[\alpha p x^{p-2} + \beta(m+1)x^{m-1}\right].
\label{eq:early_acceleration_us}
\end{equation}
Therefore, the conditions $p > 2$ and $m > 1$ ensure that $\lim_{a\to 0}\frac{\ddot a}{a}=0$. \\

At late times, $x \to \infty$, the transient contribution vanishes exponentially, whereas the saturating term approaches $\beta x$. As a result,
$U(x) \simeq 1+\beta x$, and
\begin{equation}
\dot a \simeq F + La.
\label{eq:late_adot_us}
\end{equation}
The corresponding asymptotic solution can be written as
\begin{equation}
a(t) \simeq \left(a_0+\frac{F}{L}\right)e^{L(t-t_0)} - \frac{F}{L},
\label{eq:late_scale_factor_us}
\end{equation}
where $a_0$ is an integration constant associated with the asymptotic solution. Thus, $H \to L$ and $\frac{\ddot a}{a} \to L^2$ and the universe approaches an asymptotically de Sitter regime. Note that in contrast with the early-time limit, the late-time acceleration does not vanish.  \\

The proposed expansion history constitutes an exact solution of the time-asymmetric vacuum field equations. Indeed, once the function $u(a)$ is prescribed, the corresponding vacuum function is reconstructed as $f(a)=u(a)/a$, and both of the field equations are satisfied identically. The scale factor can be determined implicitly by integrating $dt=da/u(a)$. Substituting Eq. (\ref{eq:adot_transient_saturating}), we obtain
\begin{equation}
t-t_0 = \int_{\RevisionFive{0}}^{a(t)} \frac{d\tilde a}{F+C\tilde a^p e^{-\tilde a/a_*} + L\tilde a\left[1-e^{-(\tilde a/a_*)^m}\right]}.
\label{eq:implicit_scale_factor}
\end{equation}
For general values of the model parameters, this quadrature does not admit an elementary closed-form inverse; nevertheless, it provides an exact implicit form of $a(t)$ applicable throughout the cosmic expansion.

\subsection{Phases of Acceleration and Transition Points}

The sign of the acceleration is determined by the first derivative of $U(x)$, derived as
\begin{equation}
U_x = \alpha x^{p-1}e^{-x}(p-x) + \beta\left[1-e^{-x^m}+mx^m e^{-x^m}\right].
\label{eq:Ux_us}
\end{equation}
For $0 < x \leq p$, both terms in $U_x$ are nonnegative, and the second term is strictly positive for $\beta>0$ and $x>0$. Therefore,
\begin{equation}
U_x>0 \Leftarrow 0<x\leq p.
\end{equation}
For $x>p$, the transient contribution becomes negative, whereas the saturating contribution remains positive. It is therefore possible for $U_x$ to become negative over an intermediate interval and subsequently return to positive values. To determine the condition for such a decelerating interval, we define $S_m(x)=1-e^{-x^m}+mx^m e^{-x^m}$ and for $x>p$, write the equation $U_x=0$ as
\begin{equation}
\alpha= \frac{\beta S_m(x)e^x}{x^{p-1}(x-p)}.
\label{eq:critical_alpha_function_us}
\end{equation}
The function on the right-hand side diverges as $x\to p^+$ and as $x\to\infty$. Therefore, it has a finite positive minimum. We define
\begin{equation}
\alpha_{\rm crit}(p,m,\beta) = \min_{x>p} \frac{\beta S_m(x)e^x}{x^{p-1}(x-p)}.
\label{eq:alpha_critical_us}
\end{equation}
If $\alpha>\alpha_{\rm crit}(p,m,\beta)$, $U_x$ becomes negative over a finite interval. \ReviewReplace{Generically, there are two roots}{There are therefore at least two transition roots} $x_1$ and $x_2$, satisfying $p<x_1<x_2$, which are determined implicitly by
\begin{equation}
\alpha x^{p-1}e^{-x}(p-x) + \beta\left[1-e^{-x^m}+mx^m e^{-x^m}\right] = 0.
\label{eq:transition_equation_us}
\end{equation}
\ReviewReplace{The resulting expansion history is}{When there are exactly two transition roots, the expansion history is}
\begin{equation}
\begin{array}{lll}
\ddot a>0, & 0<x<x_1,
& \text{accelerated expansion},\\
\ddot a<0, & x_1<x<x_2,
& \text{decelerated expansion},\\
\ddot a>0, & x>x_2,
& \text{accelerated expansion}.
\end{array}
\label{eq:three_phases_us}
\end{equation}
At $\alpha=\alpha_{\rm crit}$, \ReviewReplace{the two roots merge into a degenerate critical point}{the minimum in Eq.~\eqref{eq:alpha_critical_us} is attained at a point} $x_c$, and one has $U_x(x_c)=0$, $U_{xx}(x_c)=0$. This corresponds to a tangential contact with the zero-acceleration condition rather than a finite decelerating interval. For $\alpha < \alpha_{\rm crit}$, the acceleration remains positive throughout the evolution.  \\

The deceleration parameter is defined by
\begin{equation}
q_{\rm d}=-\frac{a\ddot a}{\dot a^2} \equiv -\frac{xU_x}{U},
\label{eq:q_us}
\end{equation}
where we have used $\dot a=FU$ and $\ddot a=(F^2/a_*)UU_x$. Substituting $U_x$ from Eq. (\ref{eq:Ux_us}), we write
\begin{align}
q_{\rm d}(x)&=-\frac{x}{U(x)}
\Big\{
\alpha x^{p-1}e^{-x}(p-x)
\nonumber\\
&+\beta\left[
1-e^{-x^m}+mx^m e^{-x^m}
\right]
\Big\}.
\label{eq:q_explicit_us}
\end{align}
The transition points $x_1$ and $x_2$ can be identified by $q_{\rm d}(x_1)=q_{\rm d}(x_2)=0$. The sign of $q_{\rm d}$ is negative during accelerated expansion and positive during decelerated expansion. One can check that at late times, $q_{\rm d}(x) \to -1$. The model therefore interpolates between an initially coasting regime and a late-time de Sitter regime, with an intermediate decelerating phase\ReviewAdd{ if $\alpha>\alpha_{\rm crit}$}.  \\

Although \RevisionFive{$\ddot a\to0$ as $x\to0$ for $p>1$ and $m>0$}, the two deformation terms contribute differently and there is a departure
from the coasting solution into an early accelerating solution. In particular, the leading contributions to the acceleration become comparable when
\begin{equation}
\alpha p x^{p-2} = \beta(m+1)x^{m-1}.
\end{equation}
For $p\neq m+1$, equality of these leading early-time contributions defines the approximate crossover scale below. This estimate applies when $x_{\rm cross}\ll1$ and identifies a change in their relative importance; it does not mark the onset of acceleration :
\begin{equation}
x_{\rm cross} = \left[\frac{\beta(m+1)}{\alpha p}\right]^{1/(p-m-1)}.
\end{equation}

\subsection{Validity of the Schwarzian sum rule}
We recall the definition introduced earlier, $\dot a=u(a)$, and write $\ddot a=uu_a$ and $\dddot a=u(u_a^2+uu_{aa})$, where subscripts denote derivatives with respect to $a$. Therefore, the Schwarzian derivative of the scale factor can be written as
\begin{equation}
\{a,t\}=uu_{aa}-\frac12u_a^2.
\label{eq:schwarzian_u_general_us}
\end{equation}
Using the redefinition $u = FU(x)$ and Eqs. (\ref{eq:dimensionless_parameters_us}) and (\ref{eq:U_dimensionless}), we derive the Schwarzian as
\begin{eqnarray}\nonumber
&&\{a,t\}=\frac{F^2}{a_*^2} \Bigg\{U\Bigg[\alpha x^{p-2}e^{-x} \left(x^2-2px+p(p-1)\right)\\&&\nonumber
+\beta m x^{m-1}e^{-x^m} \left((m+1)-mx^m\right) \Bigg] - \frac12\Bigg[\alpha x^{p-1}\\&&\label{eq:schwarzian_explicit_us}
e^{-x}(p-x) +\beta\left(1-e^{-x^m}+mx^m e^{-x^m}\right) \Bigg]^2 \Bigg\}.
\end{eqnarray}

At early times, the leading order terms are
\begin{equation}
\{a,t\}\sim\frac{F^2}{a_*^2}\Big[\alpha p(p-1)x^{p-2}+\beta m(m+1)x^{m-1}\Big],
\label{eq:schwarzian_early_us}
\end{equation}
where terms of higher order in $x$ have been omitted. For $p>2$ and $m>1$, the Schwarzian tends to zero at the initial boundary. At late times, $U\sim\beta x$, $U_x\sim\beta$, and $U_{xx}\rightarrow0$ exponentially. Therefore,
\begin{equation}
\lim_{x \to \infty}\{a,t\} = -\frac{F^2\beta^2}{2a_*^2} = -\frac{L^2}{2}.
\label{eq:schwarzian_late_us}
\end{equation}

We recall that the \ReviewReplace{Schwarzian}{weighted Schwarzian} can be written as a total derivative $\frac{d}{dt}\left(\frac{\ddot a}{\dot a^{3/2}}\right) = \frac{\{a,t\}}{\sqrt{\dot a}}$ and based on this the global integral sum rule is defined as
\begin{equation}
\int_{t_i \to 0}^{t_f \to \infty} \frac{\{a,t\}}{\sqrt{\dot a}}\,dt = \left[\frac{\ddot a}{\dot a^{3/2}}\right]_{t_i \to 0}^{t_f \to \infty}.
\label{eq:sumrule_identity_us}
\end{equation}
Considering $\dot a=u(a)$, the boundary expression reduces to
\begin{equation}
\frac{\ddot a}{\dot a^{3/2}} = \frac{u_a}{\sqrt u} = \frac{\sqrt F}{a_*}\frac{U_x}{\sqrt U}.
\label{eq:boundary_us}
\end{equation}

At the initial boundary, for $p>1$ and $m>0$, $\lim_{x\to 0}\frac{U_x}{\sqrt U}=0$. At the future boundary, $U(x)\sim\beta x$ and $U_x(x)\to \beta$. Therefore,
\begin{equation}
\lim_{x\to\infty}\frac{U_x}{\sqrt U} = \lim_{x\to\infty}\frac{\beta}{\sqrt{1+\beta x}} \to 0.
\end{equation}
Therefore, it follows that
\begin{equation}
\int_0^\infty \frac{\{a,t\}}{\sqrt{\dot a}}\,dt=0,
\label{eq:sumrule_us}
\end{equation}
and the model of unified expansion satisfies the boundary prescription of a global cosmological sum rule. Note that the late-time Schwarzian itself is nonzero; the vanishing of the sum-rule boundary contribution follows from the behavior of $\frac{\ddot a}{\dot a^{3/2}}$, not from requiring the Schwarzian to vanish pointwise.

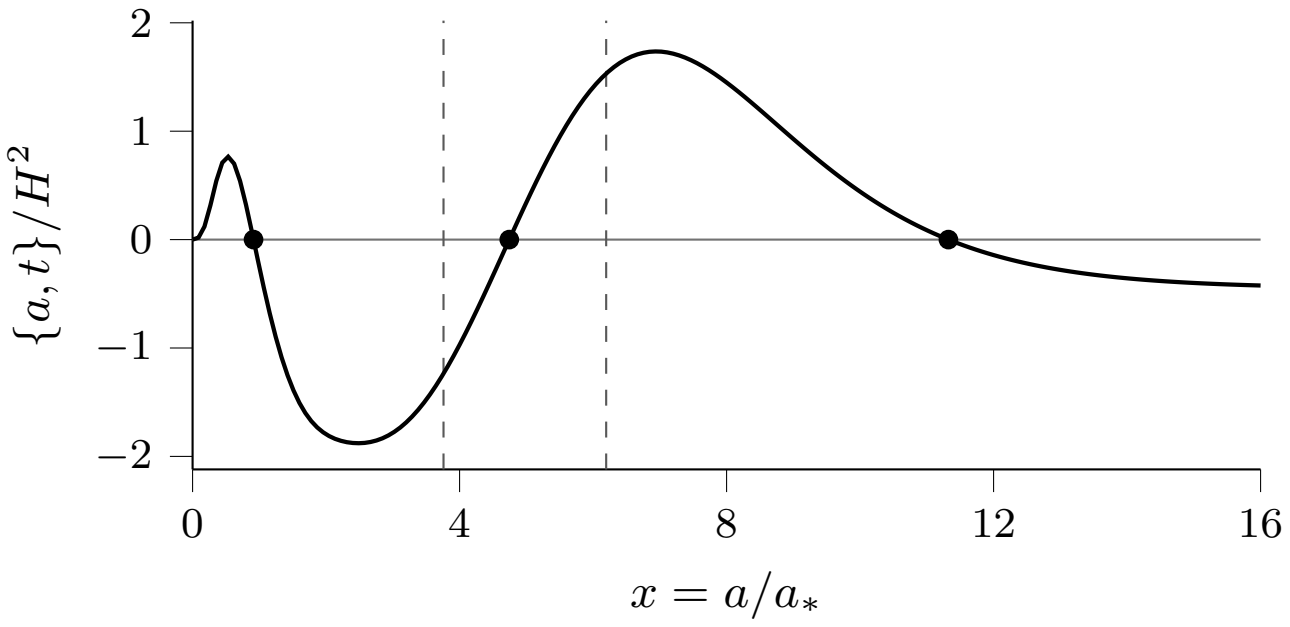
\begin{figure}[tb]
\centering
\ifshowreview\colorlet{crossingink}{blue}\else\colorlet{crossingink}{black}\fi
\color{crossingink}
\begin{tikzpicture}
\begin{axis}[
  width=\columnwidth, height=4.55cm,
  xmin=0, xmax=16, ymin=-2.12, ymax=2.02,
  xtick={0,4,8,12,16}, ytick={-2,-1,0,1,2},
  xlabel={$x=a/a_*$}, ylabel={$\{a,t\}/H^2$},
  axis lines=left, tick align=outside,
  axis line style={draw=crossingink,thin,-},
  tick style={draw=crossingink}, tick label style={color=crossingink,font=\footnotesize},
  label style={color=crossingink,font=\small},
  declare function={
    fu(\x)=1+4*\x^3*exp(-\x)+\x*(1-exp(-\x^2));
    fux(\x)=4*\x^2*exp(-\x)*(3-\x)+1+(2*\x^2-1)*exp(-\x^2);
    fuxx(\x)=4*\x*exp(-\x)*(\x^2-6*\x+6)+2*\x*exp(-\x^2)*(3-2*\x^2);
  }]
  \draw[crossingink!55,thin] (axis cs:0,0) -- (axis cs:16,0);
  \foreach \transition in {3.759204,6.196006}{
    \edef\drawtransition{\noexpand\draw[crossingink!65,dashed,thin]
      (axis cs:\transition,-2.12) -- (axis cs:\transition,2.02);}
    \drawtransition
  }
  \addplot[crossingink,thick,no marks,domain=0:16,samples=181]
    {x^2*(fu(x)*fuxx(x)-0.5*fux(x)^2)/fu(x)^2};
  \addplot[only marks,mark=*,mark size=1.65pt,crossingink]
    coordinates {(0.913064,0) (4.744417,0) (11.323274,0)};
\end{axis}
\end{tikzpicture}
\caption{\ReviewAdd{Schwarzian crossings (dots) for $(p,m,\alpha,\beta)=(3,2,4,1)$. The acceleration changes sign at the dashed lines, placing one crossing in each phase.}}
\label{fig:three_crossings}
\end{figure}

\ReviewAdd{In the three-phase history of Eq.~\eqref{eq:three_phases_us}, $B=\ddot a/\dot a^{3/2}$ vanishes at both acceleration transitions and at the initial and final boundaries. Within each phase $B$ departs from zero and returns to zero, so its derivative $\dot B=\{a,t\}/\sqrt{\dot a}$ takes both signs. Thus the Schwarzian changes sign at least once per phase (Fig.~\ref{fig:three_crossings}).}

\section{Effective Equation of State of the Time-Asymmetric Vacuum}
\label{sec:phantom_crossing}

Based on our discussion so far, one can interpret the volume-dependent modification of the field equation as a geometric source based on the Hamiltonian constraint, with an effective vacuum energy density and pressure. Using Eqs. (\ref{eq:frw1}) and (\ref{eq:frw2}), we derive the effective equation of state of the modified vacuum as
\begin{equation}
w_{\rm vac} \equiv \frac{p_{\rm vac}}{\rho_{\rm vac}} = -1-2V\frac{f_V}{f},
\label{eq:w_vac_general}
\end{equation}
where $f_V = \frac{df}{dV}$. It is straightforward to see that any departure from $w_{\rm vac} = -1$ is governed solely by the logarithmic derivative of $f(V)$. Moreover, we can identify the conditions under which the effective vacuum is quintessence-like or phantom-like. For an expanding branch with $f(V)>0$,
\begin{equation}
\begin{array}{lll}
f_V<0 &\Longrightarrow& w_{\rm vac}>-1,\\
f_V=0 &\Longrightarrow& w_{\rm vac}=-1,\\
f_V>0 &\Longrightarrow& w_{\rm vac}<-1.
\end{array}
\label{eq:phantom_sign_conditions}
\end{equation}
Therefore, a necessary and sufficient condition for a phantom-divide crossing along a monotonic cosmological evolution is a change in sign of $f_V$. The crossing volume $V_c$ can be determined by
\begin{equation}
f_V(V_c)=0,\qquad f(V_c)\neq0.
\label{eq:phantom_crossing_condition}
\end{equation}
For a nondegenerate crossing, we additionally need $f_{VV}(V_c)\neq 0$. Therefore, a stationary point of the volume-dependent vacuum function
corresponds to the cosmological-constant boundary, while a change in the sign of its slope determines whether the effective vacuum crosses from the non-phantom to the phantom regime or vice versa. \\

A useful expression for the effective equation of state can be written using $V=V_0a^3$, the dimensionless variable $x$, the function $U(x)$, and $f(a)=\frac{F}{a_*}\frac{U(x)}{x}$, as
\begin{equation}
w_{\rm vac}(x) = -\frac{1}{3}-\frac{2xU_x}{3U} \equiv \frac{2q_{\rm d}(x)-1}{3}.
\label{eq:wq_vac_relation}
\end{equation}
The last equality gives us a relation between the effective vacuum equation of state and the deceleration parameter. In particular, we can now note that
\begin{equation}
w_{\rm vac}<-1 \quad\Longleftrightarrow\quad q_{\rm d}<-1.
\label{eq:phantom_superacceleration}
\end{equation}
Thus, a phantom behavior requires super-acceleration, i.e., $\dot H>0$, which is not equivalent to accelerated expansion in general. An epoch with $-1<q_{\rm d}<0$ is accelerated but remains strictly on the non-phantom side.   \\

For the unified cosmological vacuum evolution proposed earlier, we have
\begin{equation}
f(a)=\frac{F}{a} + Ca^{p-1}e^{-a/a_*} + L\left[1-e^{-(a/a_*)^m}\right].
\label{eq:f_phantom_model}
\end{equation}
The possible phantom-divide crossing points are determined by the condition
\begin{equation}
-\frac{F}{a^2} + Ca^{p-2}e^{-x}(p-1-x)+\frac{Lm}{a_*}x^{m-1}e^{-x^m} = 0.
\label{eq:phantom_roots_model}
\end{equation}

It can be easily seen that at late times ($a \to \infty$), $f(a)\to L$, $\frac{df}{da} \sim -\frac{F}{a^2}$ and $w_{\rm vac}\longrightarrow-1^+$. Therefore, the effective vacuum always approaches the cosmological constant boundary from the non-phantom side at late times. This provides a simple \textit{no-crossing criterion}. If $f_V(V)\leq 0$ is maintained throughout the cosmological evolution, then $w_{\rm vac}\geq-1$ : the effective vacuum cannot enter the phantom regime. Similarly, if $f_V(V)\geq0$ throughout the evolution, then $w_{\rm vac}\leq-1$ and once again, there can be no crossing. \textit{For a positive, differentiable volume-dependent vacuum function, a phantom-divide crossing requires a change in the sign of its volume derivative}. Monotonic vacuum functions cannot exhibit phantom-divide crossing. 

\section{Effective Null Energy Condition for the Vacuum}
The null energy condition (NEC) requires $T_{\mu\nu}k^\mu k^\nu\geq 0$, for every null vector $k^\mu$. For a homogeneous and isotropic effective vacuum source, this condition reduces to $\rho_{\rm vac}+p_{\rm vac}\geq 0$. We now examine this condition for the unified expansion history discussed above. Using Eqs. (\ref{eq:frw1}) and (\ref{eq:frw2}) for $\rho = p = 0$, we find that
\begin{equation}
\rho_{\rm vac}+p_{\rm vac} =-\frac{af f_a}{4\pi G} =-\frac{\dot H}{4\pi G}.
\end{equation}
The NEC is thus equivalent to $af f_a\leq 0$, or, since $a>0$ and $f>0$ on the expanding branch, simply, $f_a\leq 0$. Alternatively, we can say that the effective vacuum satisfies the NEC as long as $\dot H\leq 0$ : the Hubble parameter is non-increasing. Any phase with $\dot H>0$, corresponding to a super-accelerated expansion, violates the effective vacuum NEC. For the unified expansion model, we have 
\begin{equation}
\dot a=F+Ca^{{p}} e^{-a/a_*} + La\left[1-e^{-(a/a_*)^m}\right],
\end{equation}
where $F, C, L, a_*, p, m > 0$. In terms of the reduced variables and parameters $x=\frac{a}{a_*}$, $\alpha=\frac{Ca_*^{p}}{F}$ and $\beta = \frac{La_*}{F}$, we have
\begin{equation}
\dot a=F U(x),~U(x)=1+\alpha x^p e^{-x} + \beta x\left(1-e^{-x^m}\right).
\end{equation}
We find that the effective NEC combination behaves as
\begin{equation}
\rho_{\rm vac}+p_{\rm vac} =\frac{F^2}{4\pi G a_*^2}\frac{U(x)}{x^2}\left[U(x)-xU_x(x)\right].
\end{equation}
Since $U(x)>0$, the NEC is satisfied whenever $U(x)-xU_x(x)\geq 0$. More explicitly, this condition can be reduced to
\begin{equation}
1+\alpha x^{p} e^{-x}(1-\mathreplace{n}{p}+x) - \beta m x^{m+1}e^{-x^m}\geq0.
\end{equation}

Importantly, the NEC is satisfied asymptotically at both ends of the expansion history. Indeed,
\begin{equation}
\lim_{x\to0}\left(U-xU_x\right)=1,~~\lim_{x\to\infty}\left(U-xU_x\right)=1.
\end{equation}
Therefore, $\rho_{\rm vac}+p_{\rm vac}>0$ sufficiently close to the early and late-time regimes. \ReviewReplace{At intermediate values of the scale factor, however, it is expected that the two correction terms will compete. In particular, the negative contribution proportional to $\beta$ can make the NEC combination negative.}{For the parameters of Fig.~\ref{fig:three_crossings}, $U-xU_x=1-6/e<0$ at $x=1$. The effective vacuum therefore crosses the phantom divide on both sides of $x=1$ while satisfying the global sum rule.}

\section{Constraints on Time-Asymmetric Vacuum from Late-time Cosmology}
\label{sec:late_time_constraints}

We now investigate how the observed late-time expansion history can constrain the functional form of the time-asymmetric modification $f(V)$. We use the observed near-$\Lambda$CDM behaviour of the present universe to establish constraints on $f(V)$ and its derivatives. For a spatially flat FLRW spacetime, the modified Friedmann equations, in presence of matter are
\begin{align}
H^2 &= \frac{8\pi G}{3}\rho_m+f^2(V),
\label{eq:modified_friedmann_late}
\\
\dot H &= -4\pi G(\rho_m+p_m)
+af(V)\frac{df}{da}.
\label{eq:modified_raychaudhuri_late}
\end{align}
We consider a separately conserved pressureless matter component, $p_m=0$, $\rho_m=\rho_{m0}a^{-3}$, and identify the volume variable as $V = V_0 a^3$, where $V_0$ denotes its present value, with the normalization $a_0=1$. The modification term in Eq. (\ref{eq:modified_friedmann_late})
can be interpreted at the homogeneous background level as an effective dark-energy contribution. Comparing with the standard Friedmann equation,
we identify an effective dark energy (DE) component as
\begin{equation}
\rho_{\rm DE}(V)=\frac{3}{8\pi G}f^2(V).
\label{eq:effective_DE_density}
\end{equation}
Assuming that the DE component is separately conserved, its density and pressure satisfy
\begin{equation}
\dot\rho_{\rm DE} + 3H(\rho_{\rm DE}+p_{\rm DE})=0.
\label{eq:effective_DE_conservation}
\end{equation}
Using $\dot V=3HV$, and Eq. (\ref{eq:effective_DE_density}), we derive the effective pressure as
\begin{equation}
p_{\rm DE} = -\frac{3}{8\pi G}\left[f^2+2Vf\frac{df}{dV}\right].
\label{eq:effective_DE_pressure}
\end{equation}
The corresponding effective equation-of-state parameter is
therefore
\begin{equation}
w_{\rm DE} \equiv\frac{p_{\rm DE}}{\rho_{\rm DE}} = -1-2\frac{d\ln f}{d\ln V}.
\label{eq:w_DE_f}
\end{equation}
It is straightforward to note that a constant $f(V)$ corresponds to a cosmological-constant contribution, whereas a nonvanishing logarithmic derivative produces a dynamical effective equation of state. To constrain the present value of the modification function, we compare Eq. (\ref{eq:modified_friedmann_late}) with the spatially flat $\Lambda$CDM expansion history,
\begin{equation}
H_{\Lambda{\rm CDM}}^2(a) =H_0^2\left[\Omega_{m0}a^{-3}+\Omega_{{\rm DE},0}\right],
\label{eq:LCDM_Hubble}
\end{equation}
where $\Omega_{m0}+\Omega_{{\rm DE},0}=1$. At the present epoch, the modified Friedmann equation yields $H_0^2=\frac{8\pi G}{3}\rho_{m0}+f^2(V_0)$. Using $\Omega_{m0}= \frac{8\pi G\rho_{m0}}{3H_0^2}$, we obtain the present-day normalization as
\begin{equation}
f(V_0)=H_0\sqrt{\Omega_{{\rm DE},0}}.
\label{eq:f_present_constraint}
\end{equation}

Similarly, we can constrain the first derivative of $f(V)$ through the effective equation of state. Writing $w_{{\rm DE},0}=-1+\epsilon_0$, Eq. (\ref{eq:w_DE_f}) gives
\begin{equation}
\left.\frac{d\ln f}{d\ln V}\right|_{V_0} = -\frac{1+w_{{\rm DE},0}}{2} = -\frac{\epsilon_0}{2}.
\label{eq:f_slope_constraint}
\end{equation}
Thus, the observational preference for an equation of state close to $w_{\rm DE}=-1$ implies that $f(V)$ should be approximately stationary around the present volume. In the exact $\Lambda$CDM limit, $f'(V_0)=0$. \\

The local behavior of the time asymmetric volume function can be explored using the cosmographic parameters, namely, the cosmological jerk $j \equiv \frac{\dddot a}{aH^3}$. For pressureless matter and a separately conserved effective dark-energy component, we write
\begin{equation}
j=1+\frac92\Omega_{\rm DE}w_{\rm DE}(1+w_{\rm DE}) - \frac32\Omega_{\rm DE} \frac{dw_{\rm DE}}{d\ln a}.
\label{eq:jerk_general}
\end{equation}
Since $V = V_0a^3$, Eq.~(\ref{eq:w_DE_f}) implies $\frac{dw_{\rm DE}}{d\ln a} = -6\frac{d^2\ln f}{d(\ln V)^2}$. Therefore, the present value of the jerk parameter is defined by
\begin{equation}
j_0=1+\frac92\Omega_{{\rm DE},0}
\left[
w_{{\rm DE},0}(1+w_{{\rm DE},0})
+2\left.
\frac{d^2\ln f}{d(\ln V)^2}
\right|_{V_0}
\right].
\label{eq:jerk_f}
\end{equation}

The symbols $x$, $\alpha$, and $\beta$ in the following local expansion are distinct from the quantities defined in Sec. \ref{sec:transient_saturating}. We introduce a logarithmic volume variable $x=\ln\left(\frac{V}{V_0}\right)$ and expand the modification function around the present epoch as
\begin{equation}
f(V)=f_0\left[1+\alpha x+\frac{\beta}{2}x^2+\mathcal O(x^3)\right],
\label{eq:f_local_expansion}
\end{equation}
where
\begin{equation}
f_0=f(V_0),~~\alpha=\left.\frac{1}{f}\frac{df}{dx}\right|_0,~~\beta=\left.\frac{1}{f}\frac{d^2f}{dx^2}\right|_0.
\end{equation}
The present-day constraints then become
\begin{align}
f_0&=H_0\sqrt{\Omega_{{\rm DE},0}},
\label{eq:f0_constraint}
\\
\alpha&=-\frac{1+w_{{\rm DE},0}}{2},
\label{eq:alpha_constraint}
\\
\beta&=\alpha^2+
\frac{j_0-1}{9\Omega_{{\rm DE},0}}
-\frac12w_{{\rm DE},0}(1+w_{{\rm DE},0}).
\label{eq:beta_constraint}
\end{align}
Therefore, the local behavior of the modification function can be written as
\begin{equation}
\begin{aligned}
f(V)=H_0\sqrt{\Omega_{{\rm DE},0}}
\Bigg[
1&-\frac{1+w_{{\rm DE},0}}{2}
\ln\left(\frac{V}{V_0}\right)
\\
&+\frac{\beta}{2}
\ln^2\left(\frac{V}{V_0}\right)
+\mathcal O\left(\ln^3\frac{V}{V_0}\right)
\Bigg].
\end{aligned}
\label{eq:f_reconstruction_local}
\end{equation}

\ReviewReplace{In the exact $\Lambda$CDM limit}{For a present-epoch match to $\Lambda$CDM}, $w_{{\rm DE},0}=-1$ and $j_0=1$, giving $\alpha=\beta=0$. The modification function is then constant through quadratic order at $V_0$; higher-order terms remain unrestricted. For a universe that is only approximately $\Lambda$CDM, however, the coefficients $\alpha$ and $\beta$ need not vanish. They encode the leading departures of the time-asymmetric contribution from a cosmological constant. These are local matching relations for specified cosmological parameters, rather than an observational fit performed here. They do not determine the global form of $f(V)$ without an additional restriction on the function.

\section{Constraints from Thermodynamic Stability Requirements}
\label{sec:thermodynamic_stability}

\ReviewDel{Having constrained the modification function through the cosmological sum rule and late-time expansion, we now explore the constraints from the stability of the effective cosmological component and the thermodynamics of the apparent horizon.} We first consider the adiabatic sound speed
of the effective fluid. The effective energy density and pressure associated with the time-asymmetric modification are given by Eqs. (\ref{eq:effective_DE_density}) and (\ref{eq:effective_DE_pressure}), from which we derive the adiabatic sound speed as
\begin{equation}
c_{a,{\rm DE}}^2 \equiv\frac{dp_{\rm DE}}{d\rho_{\rm DE}} = -2-\frac{Vf'}{f}-\frac{Vf''}{f'}.
\label{eq:effective_sound_speed}
\end{equation}

If the effective component is additionally interpreted as an adiabatic barotropic fluid, nonnegative and subluminal propagation would require $0\leq c_{a,{\rm DE}}^2\leq1$. Under that additional assumption, one obtains the conditional bound
\begin{equation}
0 \leq -2-\frac{Vf'}{f}-\frac{Vf''}{f'} \leq 1.
\label{eq:sound_speed_constraint}
\end{equation}

Here primes denote derivatives with respect to $V$, and the expression assumes $f>0$ and $f^{\prime}\ne0$. The background adiabatic derivative need not equal the physical propagation speed of perturbations in the modified gravity theory. In particular, the late-time example above gives $c_{a,{\rm DE}}^2\to-2/3$, so imposing this bound globally would exclude that example under the barotropic-fluid interpretation. A perturbative stability analysis is still required. \\

We now focus on the thermodynamic behaviour of the cosmological system enclosed by its apparent horizon. For a spatially flat FLRW universe, the apparent-horizon radius is $r_h=\frac{1}{H}$. We adopt the Bekenstein-Hawking entropy and the associated apparent-horizon temperature, defined as
\begin{equation}
S_h=\frac{\pi r_h^2}{G},~~ T_h=\frac{1}{2\pi r_h}.
\label{eq:horizon_entropy_temperature}
\end{equation}
The physical volume enclosed by the horizon is $V_h=\frac{4\pi}{3}r_h^3$\ReviewAdd{ when $r_h$ is below the spatial injectivity radius}. We assume that the matter and effective dark-energy components inside the horizon have a common temperature $T=T_h$. Their entropy contributions are denoted by $S_m$ and $S_{\rm DE}$, respectively, so that $S = S_h + S_f$ and $S_f=S_m+S_{\rm DE}$. The area law and the assignment of a Gibbs entropy to the effective geometric component are assumptions of this equilibrium description \cite{thermo1, thermo2, thermo3}. The Gibbs relations for the two components are
\begin{align}
T_h\,dS_m&=dE_m+p_m\,dV_h,
\\
T_h\,dS_{\rm DE}&=dE_{\rm DE} +p_{\rm DE}\,dV_h,
\end{align}
where
\begin{equation}
E_m=\frac{4\pi}{3}r_h^3\rho_m,~~E_{\rm DE}=\frac{4\pi}{3}r_h^3\rho_{\rm DE}.
\end{equation}
Adding the two Gibbs relations and defining $\rho=\rho_m+\rho_{\rm DE}$ and $p=p_m+p_{\rm DE}$, we find
\begin{equation}
T_h\dot S_f = 4\pi r_h^2(\rho+p)\dot r_h + \frac{4\pi}{3}r_h^3\dot\rho.
\end{equation}
Since the two components are separately conserved, the total effective fluid satisfies $\dot\rho+3H(\rho+p)=0$ and it follows that
\begin{equation}
\dot S_f= \frac{4\pi r_h^2}{T_h}(\rho+p)(\dot r_h-Hr_h).
\label{eq:fluid_entropy_rate}
\end{equation}

The horizon entropy evolves according to $\dot S_h=\frac{2\pi r_h}{G}\dot r_h$. Furthermore, the effective Raychaudhuri equation can be
written as
\begin{equation}
\dot H=-4\pi G(\rho+p).
\label{eq:effective_raychaudhuri_entropy}
\end{equation}
Using $r_h=H^{-1}$, we obtain $\dot r_h=\frac{4\pi G}{H^2}(\rho+p)$. Combining the horizon and fluid entropy contributions, we arrive at
\begin{equation}
\dot S=\dot S_h+\dot S_f =\frac{32\pi^3G}{H^5}(\rho+p)^2.
\label{eq:total_entropy_rate}
\end{equation}
Thus, for an expanding universe, $\dot S\geq0$ which establishes the generalized second law within the assumed equilibrium description.

Under these assumptions, entropy increase is automatic for $H>0$ and therefore supplies no further restriction on $f(V)$. In the units $8\pi G=1$, Eq. (\ref{eq:total_entropy_rate}) takes the form
\begin{equation}
\dot S=\frac{4\pi^2}{H^5} \left[\rho_m+(1+w_{\rm DE})\rho_{\rm DE}\right]^2.
\label{eq:entropy_rate_natural_units}
\end{equation}

To investigate whether the cosmological system can approach thermodynamic equilibrium, we introduce the variable $N=\ln a$. In the units $8\pi G=1$, the effective Raychaudhuri equation gives
\begin{equation}
\rho_m+(1+w_{\rm DE})\rho_{\rm DE} = -2HH_{,N}.
\end{equation}
Consequently, Eq. (\ref{eq:entropy_rate_natural_units}) can be expressed as
\begin{equation}
S_{,N}=\frac{16\pi^2}{H^4}(H_{,N})^2.
\label{eq:entropy_first_N}
\end{equation}
\ReviewDel{This expression is manifestly nonnegative and therefore satisfies the generalized second law.} Where $H_{,N}\ne0$, differentiating Eq.~(\ref{eq:entropy_first_N}) with respect to $N$ gives
\begin{equation}
S_{,NN}=2S_{,N} \left( \frac{H_{,NN}}{H_{,N}} - 2\frac{H_{,N}}{H} \right).
\label{eq:entropy_second_N}
\end{equation}
The conditions for increasing entropy and negative entropy curvature are
\begin{equation}
S_{,N}\geq0,\qquad S_{,NN}<0,
\label{eq:thermodynamic_conditions}
\end{equation}
or, whenever $S_{,N}>0$,
\begin{equation}
\Psi \equiv \frac{H_{,NN}}{H_{,N}}-2\frac{H_{,N}}{H} < 0.
\label{eq:Psi_negative_condition}
\end{equation}
This condition indicates that the entropy increase per e-fold decreases as the universe expands. To establish asymptotic approach to equilibrium, we additionally require
\begin{equation}
\lim_{N\rightarrow\infty}S_{,N}=0.
\label{eq:entropy_equilibrium_limit}
\end{equation}

A finite limiting entropy additionally requires convergence of $\int^{\infty}S_{,N}\,dN$; the vanishing of $S_{,N}$ alone is insufficient. Using the modified Friedmann equation we express the condition for negative entropy curvature as the differential inequality
\begin{equation}
\begin{aligned}
&\frac{12\pi G\rho_m+9Vff' + 9V^2(f'^2+ff'')}{-4\pi G\rho_m+3Vff'} \\
&\qquad{}-\frac{-12\pi G\rho_m + 9Vff'}{H^2} < 0.
\end{aligned}
\label{eq:thermodynamic_f_constraint}
\end{equation}

This divided expression applies where $-4\pi G\rho_m+3Vff^{\prime}\ne0$, equivalently $H_{,N}\ne0$. At its zeros one must differentiate Eq.~(\ref{eq:entropy_first_N}) directly. Concavity with respect to $N$ is an adopted equilibrium diagnostic, not a proof of perturbative stability. \ReviewReplace{Eqs. (\ref{eq:sound_speed_constraint}) and (\ref{eq:thermodynamic_f_constraint}) provide two conditional diagnostics of the modification function. The former concerns the adiabatic response of the effective fluid, whereas the latter describes the nature of the total entropy associated with the apparent-horizon system. These diagnostics can be considered alongside the local matching relations in Sec. \ref{sec:late_time_constraints}, provided their additional assumptions are adopted. They do not by themselves fix $f(V)$ or establish stability of the modified gravity theory.}{Neither diagnostic fixes $f(V)$.}

\section{Conclusion}
\label{sec:conclusions}

In this work, we discussed the possibility of generating cosmic expansion from a modified gravitational vacuum, within the framework of a time-asymmetric extension of general relativity. Our motivation was to explore vacuum solutions in this setup and see if without hand-fitting an exotic energy component into the Lagrangian, the gravitational vacuum itself can drive the cosmic expansion. We obtained exact background solutions by reconstructing the vacuum deformation. We employed the Schwarzian derivative and the associated cosmological sum rule as a geometric/kinematic selection criterion to examine a set of admissible expansion histories. The time-asymmetry modified vacuum acts as an independent source in the field equations while the Schwarzian imposes integral constraints on the scale factor behavior at the boundaries of cosmic evolution. \RevisionFive{The global sum rule requires equal endpoint limits of $B=\ddot a/\dot a^{3/2}$. For the three-phase solution constructed here, both limits vanish.}  \\

The modified theory considered here is based on the Hamiltonian formulation of time-asymmetric gravity, in which a term depending on the global spatial volume and the trace of the gravitational momentum modifies the Hamiltonian constraint. The resulting Friedmann equations contain a volume-dependent contribution that can influence the cosmological dynamics even in the absence of conventional matter sources. For a spatially flat vacuum we derived\ReviewAdd{ under the coasting condition $\ddot a=0$} that the Hubble function should behave as $H(a) \equiv f(a) = \frac{F}{a}$, where $f(a)$ is the spatial volume correction in the field equations. This allowed us to recover a coasting solution from the zero-acceleration condition. Interestingly, this behavior is not exclusive to the modified theory, since the global Schwarzian sum rule in standard general relativity also \ReviewReplace{selects}{admits} a Milne-like initial expansion under the appropriate boundary prescription.  \\

Although the analysis was primarily developed for a spatially flat cosmological background, the inclusion of a non-vanishing spatial curvature $k$ does not alter the essential structure of the acceleration equation or the Schwarzian sum-rule identity. It enters the Friedmann constraint and modifies the normalization of the corresponding coasting solution, while the sum-rule condition continues to be governed by the same boundary structure. In this sense, spatial curvature changes the scale of the \RevisionFive{coasting} solution without changing the underlying constraint imposed by the Schwarzian integral. Furthermore, the sum rule can be realized through two complementary choices of boundary conditions. One can either require the acceleration $\ddot a$ to vanish at the initial and final boundaries, or, more generally, can impose the vanishing of the boundary quantity $\ddot a/\dot a^{3/2}$ at these boundaries. The latter is \ReviewReplace{the direct}{a sufficient} condition emerging from the integrated Schwarzian identity and is therefore the more general formulation; the former provides a sufficient realization whenever $\dot a$ remains finite and non-zero. \\

We proposed a transient-saturating deformation of the vacuum modification function $f(a)$ to investigate whether a unified expansion history of the universe can be realized in this framework. The reconstructed history satisfies the vacuum field equations and the global sum rule. The proposed prescription interpolates between an initially Milne-like regime and a late-time de Sitter phase. We showed that, for a suitable choice of the deformation parameters, the transient contribution can produce an intermediate decelerating epoch, while the saturating contribution restores acceleration at late times. The transition points and the critical condition for the appearance of a decelerating interval were characterized analytically. We also identified an approximate early-time scale at which the two leading acceleration contributions become comparable; this does not by itself establish a viable inflationary epoch.   \\

\ReviewReplace{An important result of this construction is that the global Schwarzian sum rule remains satisfied even though the Schwarzian derivative itself does not vanish at the late-time boundary.}{The weighted Schwarzian integral vanishes separately in each of the three expansion phases.} In particular, the asymptotic de Sitter regime possesses a finite, nonzero Schwarzian, whereas
the boundary quantity $\ddot a/\dot a^{3/2}$ vanishes. This distinction emphasizes that the sum rule constrains the integrated expansion history through its boundary behavior and does not require the Schwarzian to vanish pointwise at either endpoint. \\

Finally, we examined the effective-fluid interpretation of the modified vacuum. Identifying its effective energy density and pressure, we obtained an equation-of-state parameter governed by the logarithmic volume derivative of the vacuum function. This leads to a simple criterion for phantom-divide crossing. If $\frac{df}{dV} \leq 0$, then $w_{\rm vac}\geq-1$ and remains in this domain; the effective vacuum cannot enter the phantom regime. Similarly, if $\frac{df}{dV}\geq 0$ throughout the evolution, then $w_{\rm vac}\leq-1$ and remains in that domain; a crossing is again excluded. \textit{For a positive, differentiable volume-dependent $f(V)$, a phantom-divide crossing requires a change in the sign of its volume derivative}. Monotonic functions cannot exhibit such a crossing. We established that phantom behavior corresponds to super-acceleration, $\dot H>0$, and is therefore distinct from ordinary accelerated expansion. Furthermore, we examined conditional effective-fluid and horizon-thermodynamic diagnostics. The sound-speed bound requires an additional adiabatic barotropic-fluid interpretation, while the generalized second law is automatic under the assumed equilibrium prescription. Together with the local observational matching relations and the conditional entropy-concavity diagnostic, these results constrain a chosen $f(V)$ without fixing its global form or establishing perturbative stability.  \\

The results presented here suggest that a time-asymmetric gravitational vacuum can indeed provide a framework for describing different phases of cosmic expansion without introducing independently prescribed exotic components. The cosmological sum rule, based on the Schwarzian derivative, offers a kinematic restriction on the admissible expanding solutions. This work can be considered as a primary investigation since several questions remain open in this context. For instance, the inclusion of conventional matter and radiation, \ReviewReplace{the compatibility of phantom-divide crossing with the global sum rule}{the parameter range for phantom-divide crossing}, and the stability of the resulting background solutions under cosmological perturbations deserve further investigation. These issues will be important in assessing whether the present construction can be developed into a viable description of the
cosmological expansion history.

\begin{acknowledgments}
S.C. acknowledges Vellore Institute of Technology for financial support through its Seed Grant (No. SG20230027), 2023.
M.G. is supported in part by the FY2024-SGP-1-STMM Faculty Development Competitive Research Grant (FDCRGP) No.~201223FD8824 and SSH20224004 at Nazarbayev University in Qazaqstan. M.G. acknowledges the ROC (Taiwan) Ministry of Science and Technology (MOST), Grant No.~112-2112-M-002-013, the National Center for Theoretical Sciences (NCTS), and the Leung Center for Cosmology and Particle Astrophysics (LeCosPA) of National Taiwan University.
\end{acknowledgments}

\end{document}